\documentclass[11pt]{article}

\usepackage[letterpaper,margin=1in,headheight=14pt,headsep=18pt]{geometry}
\usepackage[T1]{fontenc}
\usepackage{amsmath}
\usepackage{XCharter}
\usepackage[xcharter,vvarbb]{newtxmath}
\usepackage[scaled=0.86]{FiraSans}
\usepackage{textcomp}
\usepackage{microtype}
\usepackage{graphicx}
\usepackage{xcolor}
\usepackage{array,booktabs}
\usepackage{titlesec}
\usepackage{fancyhdr}
\usepackage{tikz}
\usetikzlibrary{arrows.meta,fit,backgrounds}
\usepackage[numbers,sort&compress]{natbib}
\usepackage[font=small,labelfont={bf,sf},labelsep=period,
            justification=justified,singlelinecheck=false]{caption}
\usepackage{placeins}
\usepackage{xurl}
\usepackage{hyperref}
\usepackage[capitalise,nameinlink]{cleveref}
\definecolor{ink}{HTML}{0B0B0B}
\definecolor{ink2}{HTML}{52514E}
\definecolor{rule}{HTML}{C3C2B7}
\definecolor{petfill}{HTML}{EAF2FC}
\definecolor{petline}{HTML}{86B6EF}
\definecolor{ecgfill}{HTML}{F3F2EF}
\definecolor{ecgline}{HTML}{A9A79F}
\definecolor{panelfill}{HTML}{F7F7F5}
\definecolor{linkblue}{HTML}{1C5CAB}

\hypersetup{
  colorlinks=true, linkcolor=linkblue, citecolor=linkblue, urlcolor=linkblue,
  pdftitle={Data-driven dual cardiac and respiratory gating of myocardial perfusion PET},
  pdfauthor={Caitlin R. Randell; Kuan-Ho Su; Matthew Spangler-Bickell; Alan B. McMillan},
  pdfkeywords={myocardial perfusion imaging, data-driven gating, cardiac gating,
               respiratory motion, PET/CT, Bland-Altman},
  pdflang={en-US}
}

\titleformat{\section}{\sffamily\bfseries\large}{\thesection}{0.7em}{}
\titleformat{\subsection}{\sffamily\bfseries\normalsize}{\thesubsection}{0.7em}{}
\titleformat{\subsubsection}[runin]{\sffamily\bfseries\normalsize}{}{0em}{}[.]
\titlespacing*{\section}{0pt}{2.2ex plus 0.6ex minus 0.2ex}{0.9ex}
\titlespacing*{\subsection}{0pt}{1.8ex plus 0.5ex minus 0.2ex}{0.6ex}
\titlespacing*{\subsubsection}{0pt}{1.2ex plus 0.4ex}{0.6em}
\fancypagestyle{plain}{\fancyhf{}\fancyfoot[C]{\sffamily\footnotesize\thepage}}

\newcommand{\NH}{\textsuperscript{13}N-ammonia}
\newcommand{\tICV}{\mathrm{tICV}}
\newcommand{\ci}[1]{{\color{ink2}#1}}
\newcommand{\doi}[1]{\href{https://doi.org/#1}{doi:\nolinkurl{#1}}}

\begin{document}

\thispagestyle{plain}
\begin{flushleft}
{\fontsize{18}{22.5}\selectfont\bfseries
Data-driven dual cardiac and respiratory gating of myocardial perfusion PET\par}
\vspace{12pt}
{\large Caitlin R.~Randell\textsuperscript{1}, Kuan-Ho~Su\textsuperscript{5},
Matthew~Spangler-Bickell\textsuperscript{5} and
Alan B.~McMillan\textsuperscript{2,3,4,*}\par}
\vspace{6pt}
{\small\color{ink2}
\textsuperscript{1}Department of Biomedical Engineering,
\textsuperscript{2}Department of Electrical and Computer Engineering,
\textsuperscript{3}Department of Medical Physics, and
\textsuperscript{4}Department of Radiology,
University of Wisconsin--Madison, Madison, Wisconsin, USA;
\textsuperscript{5}GE HealthCare, Chicago, Illinois, USA\\[2pt]
\textsuperscript{*}Correspondence: \href{mailto:abmcmillan@wisc.edu}{abmcmillan@wisc.edu}\par}
\end{flushleft}

\vspace{6pt}
{\color{rule}\hrule height 0.6pt}
\vspace{8pt}
\noindent{\sffamily\bfseries Abstract}\par\vspace{4pt}
{\small
\noindent\textbf{Purpose.}
Gated \NH{} PET can measure left ventricular ejection fraction (LVEF) only when the
cardiac triggers are reliable. However, electrocardiographic (ECG) triggers are sometimes
sparse or rejected. We evaluated an automated method that derives cardiac and
respiratory triggers from reconstructed emission images and measured how its
agreement with ECG gating varies with ECG quality.

\noindent\textbf{Methods.}
Twenty-nine rest or stress \NH{} PET/CT acquisitions from 24 participants were
reconstructed as 50-ms frames. Voxels were screened by their temporal inverse
coefficient of variation, and principal component analysis with spectral selection
yielded cardiac and respiratory triggers. Heart rate and LVEF from eight-gate series
reconstructed with PET-derived and with ECG triggers were compared by Bland--Altman
analysis, stratified by technologist-assessed ECG quality and by the percentage of
ECG triggers rejected. Dual-gated (8\,$\times$\,4) series were registered non-rigidly
into motion-corrected images.

\noindent\textbf{Results.}
PET-derived triggers were obtained in all 29 acquisitions. Overall, the ECG$-$PET bias
was $-1.5$\% for LVEF (95\% limits of agreement $-16.1$\% to $13.0$\%) and
$-0.62$ beats/min for heart rate ($-12.2$ to $10.9$). In the 23 acquisitions with
fewer than 10\% of ECG triggers rejected, the limits were $-8.6$\% to $9.1$\%
and $-4.9$ to $5.0$ beats/min. Disagreement increased as fewer ECG triggers
were retained (Spearman $\rho=-0.44$ for LVEF, $-0.56$ for heart rate). In an
acquisition with 76.2\% of ECG triggers rejected, LVEF was 9\% with ECG gating and
33\% with PET gating. Respiratory correction produced little visible change in the final images.

\noindent\textbf{Conclusions.}
Image-derived triggers produced a cardiac-gated series in every acquisition and agreed
with ECG gating when the ECG was reliable. When the ECG is unreliable, PET-derived retrospective cardiac 
gating provides an alternative reconstruction.
\par}

\vspace{6pt}
\noindent{\small\textbf{Keywords:} myocardial perfusion imaging; data-driven gating;
cardiac gating; respiratory motion; PET/CT; Bland--Altman analysis\par}
\vspace{8pt}
{\color{rule}\hrule height 0.6pt}
\vspace{4pt}

\section{Introduction}

PET is widely regarded as the reference noninvasive technique for myocardial perfusion
imaging, combining high diagnostic accuracy with absolute quantification of myocardial
blood flow~\cite{dilsizian2016,murthy2018}. Gating the same acquisition adds left
ventricular volumes and ejection fraction (LVEF), and LVEF and its change from rest to
stress carry prognostic information beyond that of perfusion
alone~\cite{dorbala2009}. A single myocardial perfusion PET examination can therefore characterize both
perfusion and function, provided that the gating is reliable.

Gating requires each coincidence to be assigned to the correct cardiac phase,
conventionally from ECG R-wave triggers. When the ECG is noisy or the rhythm irregular,
triggers are missed, spurious or rejected. The gated series then loses counts (becomes noisy) and can be
distorted if the cardiac cycle is misaligned to the gating triggers. The handling of irregular beats alone changes PET-derived volumes and
LVEF~\cite{villagran2023}. Because the ECG is recorded simultaneously during the PET acquisition, a failed
recording cannot be repeated without a second injection. Respiration adds a further
source of error: it displaces the heart within each cardiac phase and biases ventricular
volumes~\cite{martinezmoller2007,tang2017}. Dual cardiac--respiratory gating addresses
both motions~\cite{martinezmoller2007,teras2010,hyun2017}, and registering the gated
images into one ``motion-frozen'' volume recovers the counts that gating divides among
bins~\cite{lemeunier2011,slomka2015}.

Data-driven gating derives these signals from the PET data themselves. Respiratory
methods based on spectral analysis of sinograms~\cite{schleyer2009}, re-binned raw
data~\cite{kesner2010}, principal component analysis (PCA)~\cite{thielemans2011} and
center-of-mass tracking~\cite{feng2018} perform as well as or better than external
devices in clinical studies~\cite{buther2016,kesner2016,walker2020} and have been
applied to cardiac PET~\cite{lassen2020}. Two problems recur: a PCA-derived signal has
an arbitrary sign~\cite{bertolli2017}, and in dynamic \NH{} studies, transit of tracer
from the liver to the lungs can invert a data-driven respiratory
signal~\cite{schleyer2014}.

Cardiac signals are weaker. B\"uther et al.\ tracked the axial center of mass in 50-ms
list-mode frames and obtained LVEF that correlated with ECG-gated LVEF ($r=0.95$) in
\textsuperscript{18}F-FDG studies with high myocardial uptake~\cite{buther2009}.
Sinogram PCA has been extended to dual gating~\cite{thielemans2014}, and list-mode dual
gating has been combined with rigid respiratory correction~\cite{serieyssol2024}. On a
long-axial-field-of-view system, 0.25-s histo-images yielded cardiac rates that matched
pulse oximetry~\cite{overbeck2024}, but LVEF from routine \textsuperscript{18}F-FDG
scans did not agree closely enough with echocardiography and multi-gated acquisition for interchangeable use~\cite{overbeck2026}. For \textsuperscript{82}Rb perfusion imaging,
phase-grouped voxels in short-frame histo-images yielded a mean absolute LVEF error of
1.8\% against ECG gating in 15 scans~\cite{guijarrogil2026}. Fast reconstruction of
frames of one second or less~\cite{spanglerbickell2021} using a list-mode reconstruction approach has already been used for data-driven
head-motion correction in brain PET~\cite{spanglerbickell2022}. Such an approach gives every voxel a time
course whose statistics can select informative voxels without an anatomical prior, and is the approach that we investigate herein.

We describe an automated pipeline that derives cardiac and
respiratory triggers from 50-ms reconstructions of \NH{} acquisitions, measure the
agreement of heart rate and LVEF with ECG gating across the observed range of ECG
quality, and show cardiac and dual motion-corrected images produced from the same
triggers.

\section{Materials and methods}\label{sec:methods}

\begin{figure}[tbp]
  \centering
\begin{tikzpicture}[
  font=\sffamily\scriptsize,
  >={Stealth[length=1.5mm,width=1.2mm]},
  box/.style={draw=rule, line width=0.45pt, rounded corners=1.5pt, fill=white,
    align=center, text width=20.6mm, minimum height=10.5mm, inner xsep=0.9mm,
    inner ysep=0.7mm},
  pet/.style={box, fill=petfill, draw=petline},
  ecg/.style={box, fill=ecgfill, draw=ecgline},
  res/.style={box, draw=ink, line width=0.7pt},
  flow/.style={->, draw=ink!75, line width=0.55pt},
  panel/.style={draw=none, fill=panelfill, rounded corners=2pt, inner xsep=1.3mm, inner ysep=2mm},
  ptitle/.style={font=\sffamily\scriptsize\bfseries, text=ink!80, inner sep=0pt},
]
\def\px{26.9mm}
\def\yb{-21.5mm}
\def\yc{-34.5mm}
\node[box] (lm)   at (0*\px, 0) {\textbf{List-mode data}\\ \raisebox{0.62ex}{\fontsize{4.4}{4.4}\selectfont 13}N-ammonia,\\ rest or stress};
\node[pet] (fr)   at (1*\px, 0) {\textbf{50-ms frames}\\ TOF-OSEM,\\ no AC or SC};
\node[pet] (ticv) at (2*\px, 0) {\textbf{Voxel screening}\\ $\mathrm{tICV}{=}\mu/\sigma$\\ $z$: 0.842--2.326};
\node[pet] (pca)  at (3*\px, 0) {\textbf{PCA}\\ of voxel time\\ courses; 15 PCs};
\node[pet] (spec) at (4*\px, 0) {\textbf{Spectral selection}\\ cardiac 1.0--3.5\,Hz\\ resp.\ 0.1--0.6\,Hz};
\node[pet] (trig) at (5*\px, 0) {\textbf{Triggers}\\ band-pass, then\\ signal extrema};
\foreach \a/\b in {lm/fr, fr/ticv, ticv/pca, pca/spec, spec/trig}
  \draw[flow] (\a) -- (\b);

\node[pet, minimum height=23.5mm] (gr) at (0*\px, {(\yb+\yc)/2})
  {\textbf{Gated recon.}\\[1pt] PET triggers\\[2pt] cardiac: 8 gates\\ dual: 8\,$\times$\,4 gates\\[2pt] TOF-BSREM, $\beta{=}70$};
\node[box] (cr) at (1*\px, \yb) {\textbf{Registration}\\ nonrigid, across\\ 8 cardiac gates};
\node[box] (dr) at (1*\px, \yc) {\textbf{Registration}\\ respiratory, then\\ cardiac};
\node[res] (ci) at (2*\px, \yb) {\textbf{Cardiac motion-}\\ \textbf{corrected image}};
\node[res] (di) at (2*\px, \yc) {\textbf{Dual motion-}\\ \textbf{corrected image}};
\draw[flow] (gr.east |- cr.west) -- (cr.west);
\draw[flow] (gr.east |- dr.west) -- (dr.west);
\draw[flow] (cr) -- (ci);
\draw[flow] (dr) -- (di);

\node[ecg] (et) at (3*\px, \yb) {\textbf{ECG triggers}\\ recorded, with\\ beat rejection};
\node[ecg] (eg) at (4*\px, \yb) {\textbf{ECG-gated series}\\ 8 gates,\\ TOF-BSREM};
\node[pet, text width=47.5mm] (pg) at (3.5*\px, \yc)
  {\textbf{PET-gated series}\\ 8 cardiac gates from panel B};
\node[res, minimum height=23.5mm] (ag) at (5*\px, {(\yb+\yc)/2})
  {\textbf{Agreement}\\[2pt] heart rate from\\ trigger intervals\\[2pt] LVEF (QPET)\\[2pt] ECG $-$ PET,\\ by ECG quality};
\draw[flow] (et) -- (eg);
\draw[flow] (eg.east) -- (eg.east -| ag.west);
\draw[flow] (pg.east) -- (pg.east -| ag.west);

\draw[flow, rounded corners=1.5pt]
  (trig.south) -- ++(0,-3.4mm) -| (gr.north);

\begin{scope}[on background layer]
  \node[panel, fit=(lm)(trig)] (pA) {};
  \node[panel, fit=(gr)(ci)(di)] (pB) {};
  \node[panel, fit=(et)(pg)(ag)] (pC) {};
\end{scope}
\node[ptitle, anchor=south west] at ([yshift=1.2mm]pA.north west) {A\enspace Trigger extraction from emission data};
\node[ptitle, anchor=north west] at ([yshift=-1.2mm]pB.south west) {B\enspace Motion-corrected images};
\node[ptitle, anchor=north west] at ([yshift=-1.2mm]pC.south west) {C\enspace Comparison with ECG gating};
\end{tikzpicture}
  \caption{Processing pipeline. \textbf{(A)}~Triggers are derived from the emission
  data alone. \textbf{(B)}~PET-derived triggers define cardiac (8 gates) and dual
  (8 cardiac $\times$ 4 respiratory) reconstructions, which are registered non-rigidly
  into single motion-corrected images. \textbf{(C)}~An ECG-gated series from the same
  acquisition is the comparator. TOF, time of flight; OSEM, ordered-subsets expectation
  maximization; BSREM, block-sequential regularized expectation maximization; AC,
  attenuation correction; SC, scatter correction; PCs, principal components.}
  \label{fig:pipeline}
\end{figure}
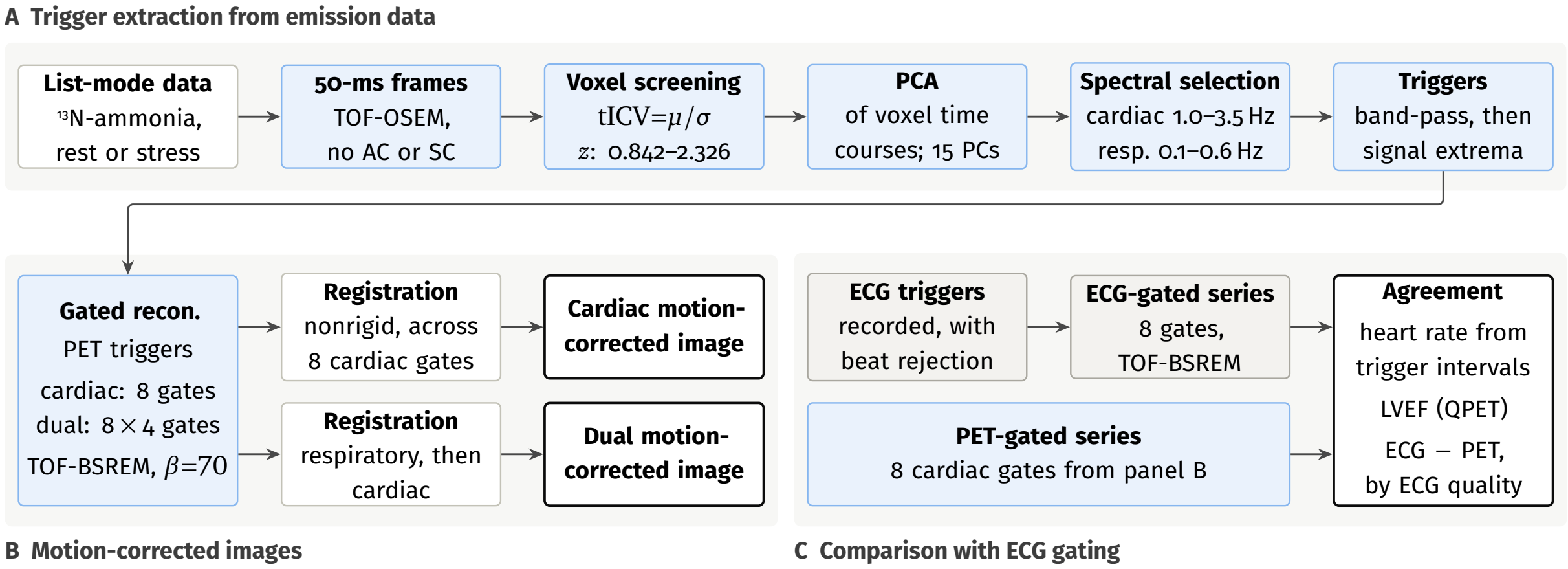

\subsection{Trigger extraction}

\Cref{fig:pipeline} summarizes the workflow. The first 12~min of list-mode data were
reconstructed with the Duetto research toolbox (GE HealthCare, Chicago, IL) as 14{,}400 contiguous
50-ms frames on a $128\times128\times71$ matrix over a 600-mm transaxial field of view
($4.7\times4.7\times2.8$-mm voxels) with time-of-flight ordered-subsets expectation
maximization (OSEM; four iterations of one subset; no attenuation or scatter
correction). Each frame was smoothed with a three-dimensional Gaussian kernel of 12-mm
full width at half maximum. For each voxel $v$, with intensity $x_t(v)$ in frame $t=1,\ldots,T$, we
computed the temporal inverse coefficient of variation
\begin{equation}
  \tICV(v)=\frac{\mu(v)}{\sigma(v)},
  \label{eq:ticv}
\end{equation}
where $\mu$ and $\sigma$ are the temporal mean and standard deviation of $x_t(v)$,
estimated from every fourth frame. With
$m$ and $s$ the spatial mean and standard deviation of $\tICV$ within a circular
transaxial mask $\mathcal{M}$ whose radius is five pixels less than that of the field of
view, we retained the voxels
\begin{equation}
  \mathcal{S}=\bigl\{\,v\in\mathcal{M}:\; m+0.842\,s<\tICV(v)\le m+2.326\,s\,\bigr\}.
  \label{eq:window}
\end{equation}
These bounds are the 80th and 99th percentiles of the standard normal distribution; they were chosen empirically and held fixed for all acquisitions. Because the spatial
distribution of $\tICV$ need not be normal, the retained fraction varies. In 50-ms
frames a voxel's temporal variance combines count-dependent reconstruction noise with
physiological fluctuation, so the window acts as a count-dependent screen: low-count,
noise-dominated voxels fall below it, and the most stable high-uptake voxels fall above
it. It does not detect periodicity, and it uses no anatomical mask or drawn region.

The retained time courses, each multiplied by its voxel's $\tICV$, formed a
$T\times|\mathcal{S}|$ matrix $X$. PCA was computed without mean-centering, from the
eigendecomposition of $XX^{\top}$. Without centering, the leading component carries the
mean image and was set aside. For each of the next 14 temporal components $y_k$ we found
the dominant frequency
\begin{equation}
  f_k^{\ast}=\arg\max_{f>0}\,\bigl|\hat{y}_k(f)\bigr|^2 .
  \label{eq:fstar}
\end{equation}
Components with $f_k^{\ast}$ in 1.0--3.5~Hz (60--210 cycles/min) were classed as
cardiac and those in 0.1--0.6~Hz (6--36 cycles/min) as respiratory. The component with
the largest eigenvalue in each class was band-pass filtered to its band, and its local maxima and
minima, at least 0.25~s apart and constrained to alternate, were located. Each cardiac
cycle, from one maximum to the next, was divided into eight gates: gate~1 straddles the
maximum and gate~5 the following minimum, each one-eighth of the cycle long, and
gates~2--4 and 6--8 divide the remaining descending and ascending segments equally.
Respiratory cycles were divided into four gates. Because a principal component has
arbitrary sign, the maximum marks a consistent but unspecified cardiac
phase~\cite{bertolli2017}. The procedure was implemented in MATLAB (The MathWorks) and
required no user input.

\subsection{Gated reconstruction and registration}

For ECG gating, each interval between successive R-wave triggers was divided into eight
equal gates, shifted earlier by half a gate so that gate~1 is centered on the R wave.
Cycles whose duration fell outside an acceptance window set for each acquisition were
rejected (for example, 1{,}000--1{,}499~ms in the acquisition of \cref{fig:cases}E--H), and the first 12~min were
used. Eight-gate cardiac series were reconstructed from the ECG gates and, separately,
from the PET-derived cardiac gates. For dual gating, each event was assigned to one of
eight cardiac and one of four respiratory gates by the PET-derived signals (32 bins).
Images were reconstructed on a $128\times128\times71$ matrix over a
357-mm field of view (2.8-mm voxels) with time-of-flight block-sequential regularized
expectation maximization (BSREM; two iterations of 34 subsets) with a relative
difference penalty ($\beta=70$)~\cite{ahn2015}.
Non-rigid registration used an offline research version of Q.Freeze~2 (GE HealthCare).
The eight cardiac gates were registered to the average cardiac state. For dual gating,
the four respiratory gates within each cardiac gate were registered first. Registration
used four resolution levels with 5, 20, 40 and 40 steepest-descent iterations.

\subsection{Participants}

We retrospectively analyzed 29 clinical \NH{} myocardial perfusion PET/CT acquisitions
(24 rest, 5 stress) from 24 patients referred for suspected cardiac disease; five
contributed both a rest and a stress acquisition (\cref{tab:cohort}). Patients received
296--555~MBq (8--15~mCi) and were scanned on a Discovery MI PET/CT system (GE
HealthCare). Data were obtained under an IRB-approved protocol with a waiver of informed consent (protocol 2016-0418).

\begin{table}[tbp]
  \centering
  \caption{Participant and acquisition characteristics.}
  \label{tab:cohort}
  \small
  \begin{tabular}{@{}lr@{}}
    \toprule
    Characteristic & Value\\
    \midrule
\multicolumn{2}{@{}l}{\textit{Participants}}\\
\quad Participants, $n$ & 24\\
\quad Women / men, $n$ & 11 / 13\\
\quad Age, years & 59.8 $\pm$ 13.4 (35--87)\\
\quad Body mass index, kg/m\textsuperscript{2} & 34.0 $\pm$ 9.2 (19.4--57.4)\\
\quad Body mass index $\geq$30 kg/m\textsuperscript{2}, $n$ & 16\\
\multicolumn{2}{@{}l}{\textit{Acquisitions}}\\
\quad Acquisitions (rest / stress), $n$ & 29 (24 / 5)\\
\quad Participants with rest and stress, $n$ & 5\\
\quad ECG triggers rejected, \% & 0.9 (0.2--8.3)\\
\quad \quad 0\% / $<$10\% / $>$50\% rejected, $n$ & 7 / 23 / 3\\
\quad Technologist-flagged poor ECG, $n$ & 2\\
\quad ECG heart rate, beats/min & 74.3 $\pm$ 17.0 (51.4--119.9)\\
\quad ECG-gated LVEF, \% & 49.8 $\pm$ 18.8 (9--85)\\
    \bottomrule
  \end{tabular}
  \par\smallskip
  \begin{minipage}{0.74\linewidth}\footnotesize
  Mean $\pm$ SD (range), median (interquartile range) or count. Body mass index is from
  height and weight at the rest acquisition. Heart rate and LVEF are per acquisition.
  \end{minipage}
\end{table}

\subsection{ECG quality and outcome measures}

ECG quality was recorded in two ways: (a) the technologist flagged acquisitions with poor
ECG, and (b) ECG-gated reconstruction applied beat rejection, from which we took the
percentage of detected triggers rejected. Scan-mean heart rate was the mean, over the
gated cycles of each method, of 60 divided by the cycle duration. For ECG gating only
retained gates contribute to this measure. LVEF was measured on each
eight-gate series with QPET (Cedars-Sinai Medical Center)~\cite{nakazato2012}.
Motion-corrected images were assessed visually.

\subsection{Statistical analysis}

For paired differences $d=y^{\mathrm{ECG}}-y^{\mathrm{PET}}$ we report the bias with a
$t$-based 95\% confidence interval (CI) and the 95\% limits of agreement,
bias\,$\pm$\,1.96\,SD~\cite{bland1986,bland1999}, with exact CIs for each
limit~\cite{carkeet2015}. We also report Lin's concordance correlation coefficient (CCC)
with a Fisher-$z$ CI~\cite{lin1989}, the number of differences within $\pm5$ units, and
two-sided Wilcoxon signed-rank tests (exact when there were no ties or zeros, otherwise
the normal approximation). Shapiro--Wilk tests and regression of $d$ on the pairwise mean
checked normality and proportional bias~\cite{bland1999}. The Spearman correlation
related $|d|$ to the percentage of ECG triggers retained. Analyses covered all
acquisitions and three subsets: technologist-acceptable ECG ($n=27$); fewer than 10\% of
triggers rejected ($n=23$); and rest acquisitions only ($n=24$), which keeps one
acquisition per participant~\cite{bland2007}. Subset results are descriptive and not
adjusted for multiplicity. Statistics were computed in Python with SciPy~1.18 from the
per-acquisition measurements in \cref{tab:peracq}.

\section{Results}

\subsection{ECG quality and trigger extraction}

\Cref{tab:cohort} summarizes the cohort; 16 of the 24 participants had a body mass index
of at least 30~kg/m\textsuperscript{2}. ECG trigger rejection was low in most
acquisitions (median 0.9\%; none in 7; fewer than 10\% in 23) but exceeded 50\% in three
rest acquisitions. Per-acquisition values are in
\cref{tab:peracq}.

\begin{table}[tbp]
  \centering
  \caption{ECG quality and paired measurements for each acquisition. Patients are in
  order of the percentage of ECG triggers rejected at rest; a stress acquisition
  ($\hookrightarrow$) is listed directly below the rest acquisition of the same patient.}
  \label{tab:peracq}
  \footnotesize
  \setlength{\tabcolsep}{5pt}
  \begin{tabular}{@{}l l r r r r r r r@{}}
    \toprule
    & & Triggers & \multicolumn{3}{c}{LVEF (\%)} & \multicolumn{3}{c}{Heart rate (beats/min)}\\
    \cmidrule(lr){4-6}\cmidrule(l){7-9}
    Acquisition & ECG quality & rejected (\%) & ECG & PET & Diff. & ECG & PET & Diff.\\
    \midrule
Rest & Acceptable & 0.0 & 71 & 73 & \textminus2 & 63.1 & 63.5 & \textminus0.5\\
\hspace{0.6em}$\hookrightarrow$\,Stress & Acceptable & 0.0 & 73 & 66 & +7 & 75.9 & 75.9 & 0.0\\
Rest & Acceptable & 0.0 & 57 & 51 & +6 & 56.8 & 57.5 & \textminus0.7\\
\hspace{0.6em}$\hookrightarrow$\,Stress & Acceptable & 0.0 & 65 & 66 & \textminus1 & 67.6 & 67.7 & \textminus0.1\\
Rest & Acceptable & 0.0 & 85 & 85 & 0 & 77.0 & 77.1 & \textminus0.1\\
Rest & Acceptable & 0.0 & 58 & 59 & \textminus1 & 96.9 & 97.2 & \textminus0.3\\
Rest & Acceptable & 0.2 & 34 & 34 & 0 & 113.3 & 114.6 & \textminus1.3\\
\hspace{0.6em}$\hookrightarrow$\,Stress & Acceptable & 0.0 & 37 & 38 & \textminus1 & 119.9 & 120.6 & \textminus0.7\\
Rest & Acceptable & 0.2 & 44 & 45 & \textminus1 & 71.3 & 70.2 & +1.1\\
Rest & Acceptable & 0.3 & 71 & 65 & +6 & 80.4 & 81.1 & \textminus0.7\\
Rest & Acceptable & 0.3 & 72 & 66 & +6 & 87.5 & 87.8 & \textminus0.3\\
Rest & Acceptable & 0.3 & 37 & 38 & \textminus1 & 61.3 & 61.5 & \textminus0.2\\
Rest & Acceptable & 0.6 & 57 & 49 & +8 & 104.9 & 105.7 & \textminus0.7\\
Rest & Acceptable & 0.8 & 62 & 67 & \textminus5 & 64.1 & 64.1 & +0.1\\
Rest & Acceptable & 0.9 & 33 & 33 & 0 & 64.4 & 64.6 & \textminus0.2\\
Rest & Acceptable & 1.3 & 57 & 54 & +3 & 70.1 & 70.1 & \textminus0.1\\
Rest & Acceptable & 7.0 & 52 & 61 & \textminus9 & 59.1 & 60.4 & \textminus1.2\\
Rest & Acceptable & 7.2 & 56 & 59 & \textminus3 & 58.0 & 60.7 & \textminus2.7\\
Rest & Acceptable & 8.1 & 23 & 23 & 0 & 73.4 & 70.3 & +3.1\\
Rest & Acceptable & 8.3 & 60 & 65 & \textminus5 & 92.3 & 81.9 & +10.4\\
Rest & Acceptable & 9.0 & 46 & 51 & \textminus5 & 69.7 & 70.0 & \textminus0.3\\
Rest & Acceptable & 12.8 & 79 & 68 & +11 & 73.5 & 66.5 & +7.0\\
Rest & Acceptable & 24.4 & 34 & 40 & \textminus6 & 64.6 & 64.3 & +0.2\\
\hspace{0.6em}$\hookrightarrow$\,Stress & Acceptable & 3.6 & 40 & 43 & \textminus3 & 60.6 & 60.7 & \textminus0.1\\
Rest & Poor & 25.4 & 44 & 57 & \textminus13 & 69.1 & 66.9 & +2.1\\
Rest & Acceptable & 65.0 & 25 & 41 & \textminus16 & 61.2 & 67.7 & \textminus6.5\\
Rest & Poor & 76.2 & 9 & 33 & \textminus24 & 51.4 & 78.2 & \textminus26.8\\
\hspace{0.6em}$\hookrightarrow$\,Stress & Acceptable & 4.7 & 42 & 36 & +6 & 78.3 & 81.5 & \textminus3.2\\
Rest & Acceptable & 85.0 & 22 & 23 & \textminus1 & 67.9 & 62.9 & +5.0\\
    \bottomrule
  \end{tabular}
  \par\smallskip
  \begin{minipage}{\linewidth}\footnotesize
  ECG quality is the technologist assessment. Differences are ECG $-$ PET; heart rate is
  the scan mean.
  \end{minipage}
\end{table}

\begin{figure}[tbp]
  \centering
  \includegraphics[width=\linewidth]{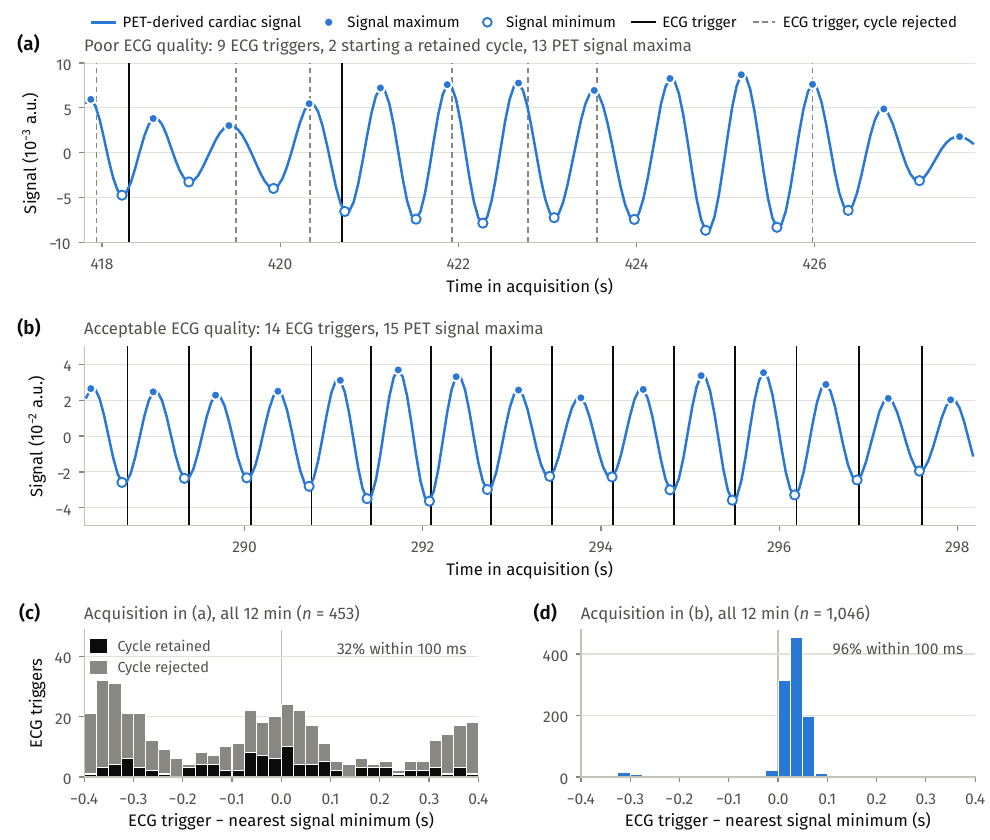}
  \caption{PET-derived cardiac signal and ECG triggers. \textbf{(a, b)}~Ten-second
  excerpts of the band-pass-filtered principal component (arbitrary units) with its
  maxima and minima and the ECG triggers, in an acquisition with poor ECG quality and
  one with acceptable ECG quality. In (a), dashed lines are triggers whose cycle was
  rejected. \textbf{(c, d)}~Time from each ECG trigger to the nearest signal minimum
  over the whole 12~min of the acquisitions in (a) and (b); bins are 25~ms wide and
  frames are 50~ms long.}
  \label{fig:trace}
\end{figure}

\begin{figure}[tbp]
  \centering
  \includegraphics[width=\linewidth]{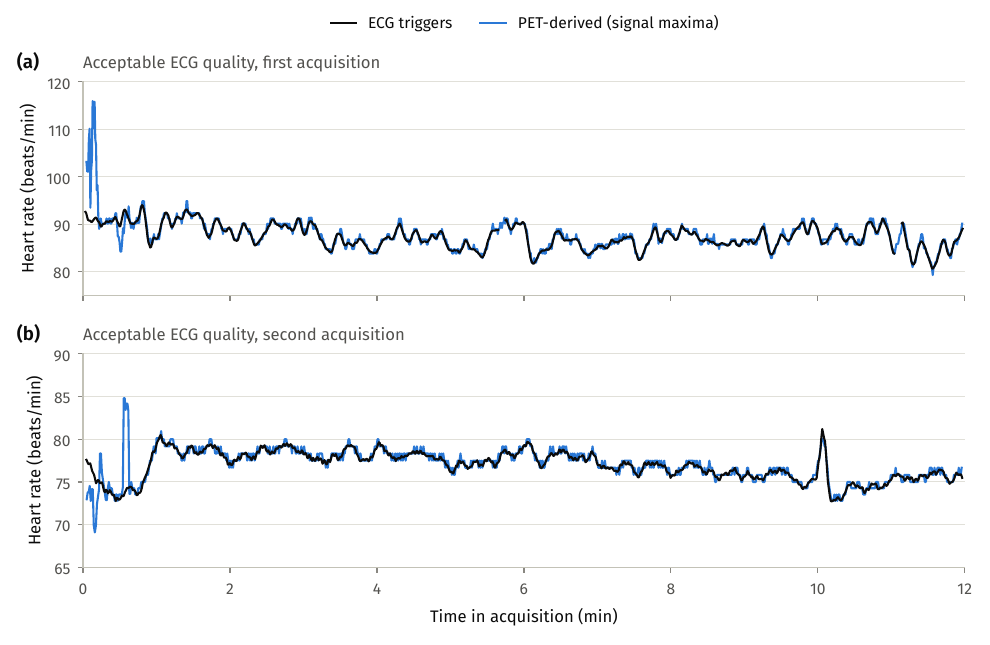}
  \caption{Heart rate from ECG triggers and from maxima of the PET-derived signal in
  two acquisitions with acceptable ECG quality, as six-cycle running means of the
  per-cycle rate; (a) is the acquisition of \cref{fig:trace}b. The PET-derived rate
  departs from the ECG in the first minute and follows it thereafter.}
  \label{fig:hrtrace}
\end{figure}

Triggers were extracted from all 29 acquisitions. Examples of a good and bad ECG case are shown in \cref{fig:trace}. In a technologist-flagged acquisition
with 76.2\% rejection, the PET-derived signal completed 13 cycles in a 10-s
interval in which the ECG yielded nine irregularly spaced triggers, two of them starting a
retained cycle (\cref{fig:trace}a); over the whole acquisition its ECG triggers showed no consistent phase relationship with the signal (\cref{fig:trace}c). With acceptable ECG, the ECG triggers coincided with minima of the PET-derived signal throughout the acquisition
(\cref{fig:trace}b,\,d). In two acquisitions with acceptable ECG, \cref{fig:hrtrace} shows that the running-mean heart
rates from the two methods followed each other after the first minute, including
transient changes in rate.

\subsection{Agreement with ECG gating}\label{sec:agreement}

\begin{figure}[tbp]
  \centering
  \includegraphics[width=\linewidth]{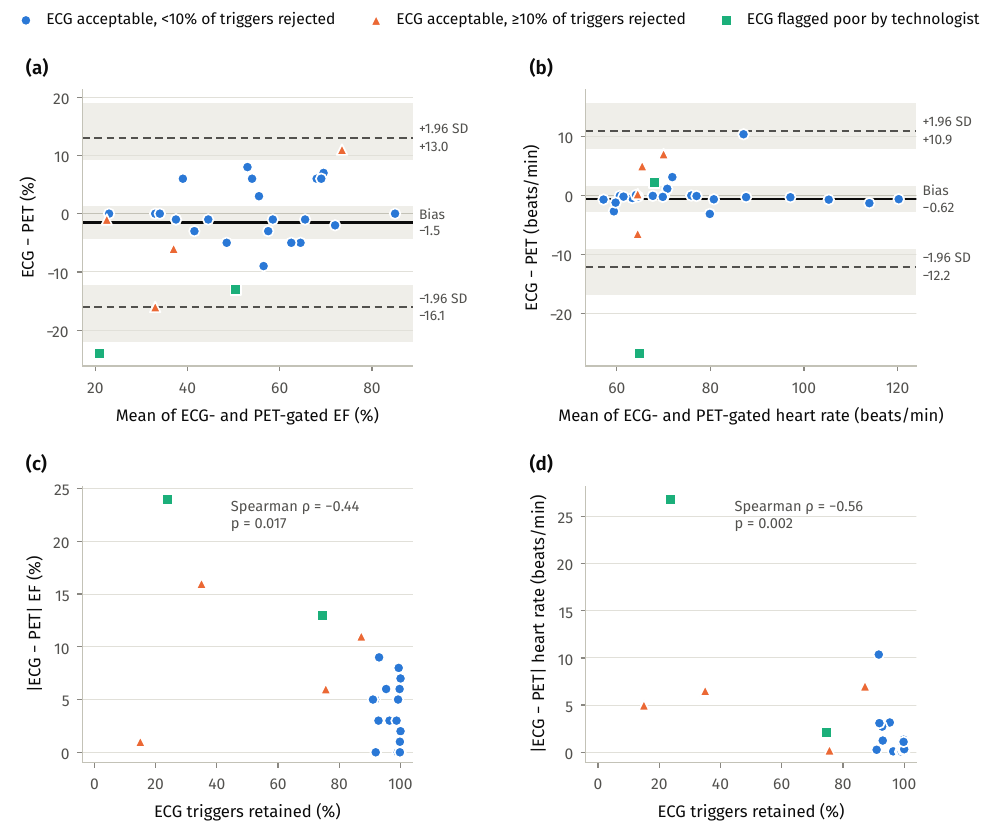}
  \caption{Agreement with ECG gating and its dependence on ECG quality (29 acquisitions).
  \textbf{(a,\,b)}~Bland--Altman plots for LVEF and scan-mean heart rate: bias (solid),
  95\% limits of agreement (dashed) and their 95\% confidence intervals (gray bands).
  \textbf{(c,\,d)}~Absolute difference versus the percentage of ECG triggers retained.
  Markers give ECG quality: technologist-acceptable with fewer than 10\% of triggers
  rejected (circles) or 10\% or more (triangles), and technologist-flagged poor
  (squares).}
  \label{fig:agreement}
\end{figure}

Across all acquisitions (\cref{tab:agreement}, \cref{fig:agreement}a,\,b), the LVEF bias
was $-1.5$\% (95\% CI $-4.3$\% to $1.3$\%; limits of agreement $-16.1$\% to
$13.0$\%; CCC 0.905), with 17 of 29 differences within $\pm5$\%. The heart-rate bias
was $-0.62$~beats/min (95\% CI $-2.86$ to $1.62$; limits $-12.2$ to $10.9$; CCC 0.937).
Wilcoxon tests did not detect a shift ($p=0.44$ for LVEF, $p=0.17$ for heart rate).

Excluding the two flagged bad ECG acquisitions narrowed the limits to $-11.5$\% to $11.0$\%
and $-5.9$ to $6.4$~beats/min. With fewer than 10\% of triggers
rejected, the limits were $-8.6$\% to $9.1$\% (CCC 0.957; mean absolute
difference 3.4\%) and $-4.9$ to $5.0$~beats/min (CCC 0.990), and every LVEF difference was
within $\pm10$\%. In this subset, PET-derived heart rate exceeded ECG heart rate in
19 of 23 acquisitions (median difference $-0.27$~beats/min; $p=0.021$), an offset of
less than 0.5\%. The rest-only analysis, which includes all four acquisitions with at
least 25\% rejection, yielded the widest limits ($-17.5$\% to $13.1$\%;
$-13.3$ to $12.1$~beats/min).

Heart-rate differences
were heavy-tailed (Shapiro--Wilk $p<0.001$ in every subset). LVEF differences rose with
the pairwise mean across all acquisitions (slope 0.19, $p=0.022$) but not with fewer than
10\% rejection (0.02, $p=0.72$); heart rate showed no proportional bias ($p\geq0.49$).

\begin{table}[tbp]
  \centering
  \caption{Agreement between ECG-gated and PET-gated measurements (ECG $-$ PET): the
  estimate, with its 95\% confidence interval beneath.}
  \label{tab:agreement}
  \footnotesize
  \setlength{\tabcolsep}{4.2pt}
  \begin{tabular}{@{}l c c c c c c c@{}}
    \toprule
    Subset & $n$ & Bias & Lower LoA & Upper LoA & CCC & $|d|\le5$ & $p$\\
    \midrule
\multicolumn{8}{@{}l}{\textit{Left ventricular ejection fraction (\%)}}\\[2pt]
All acquisitions & 29 & \textminus1.5 & \textminus16.1 & 13.0 & 0.905 & 17/29 & 0.44\\
\ci{} & & \ci{(\textminus4.3, 1.3)} & \ci{(\textminus22.1, \textminus12.2)} & \ci{(9.2, 19.1)} & \ci{(0.820, 0.951)} & & \\[2pt]
Technologist-acceptable ECG & 27 & \textminus0.3 & \textminus11.5 & 11.0 & 0.941 & 17/27 & 0.90\\
\ci{} & & \ci{(\textminus2.5, 2.0)} & \ci{(\textminus16.5, \textminus8.5)} & \ci{(8.0, 15.9)} & \ci{(0.880, 0.972)} & & \\[2pt]
$<$10\% of triggers rejected & 23 & +0.2 & \textminus8.6 & 9.1 & 0.957 & 16/23 & 0.81\\
\ci{} & & \ci{(\textminus1.7, 2.2)} & \ci{(\textminus12.9, \textminus6.1)} & \ci{(6.5, 13.4)} & \ci{(0.903, 0.982)} & & \\[2pt]
Rest only, one per participant & 24 & \textminus2.2 & \textminus17.5 & 13.1 & 0.899 & 14/24 & 0.28\\
\ci{} & & \ci{(\textminus5.5, 1.1)} & \ci{(\textminus24.7, \textminus13.1)} & \ci{(8.8, 20.3)} & \ci{(0.797, 0.951)} & & \\
\addlinespace[5pt]
\multicolumn{8}{@{}l}{\textit{Scan-mean heart rate (beats/min)}}\\[2pt]
All acquisitions & 29 & \textminus0.62 & \textminus12.2 & 10.9 & 0.937 & 25/29 & 0.17\\
\ci{} & & \ci{(\textminus2.86, 1.62)} & \ci{(\textminus17.0, \textminus9.1)} & \ci{(7.9, 15.7)} & \ci{(0.871, 0.970)} & & \\[2pt]
Technologist-acceptable ECG & 27 & +0.25 & \textminus5.9 & 6.4 & 0.983 & 24/27 & 0.15\\
\ci{} & & \ci{(\textminus0.99, 1.50)} & \ci{(\textminus8.6, \textminus4.2)} & \ci{(4.7, 9.1)} & \ci{(0.962, 0.992)} & & \\[2pt]
$<$10\% of triggers rejected & 23 & +0.05 & \textminus4.9 & 5.0 & 0.990 & 22/23 & 0.021\\
\ci{} & & \ci{(\textminus1.05, 1.14)} & \ci{(\textminus7.3, \textminus3.5)} & \ci{(3.6, 7.4)} & \ci{(0.976, 0.996)} & & \\[2pt]
Rest only, one per participant & 24 & \textminus0.57 & \textminus13.3 & 12.1 & 0.909 & 20/24 & 0.44\\
\ci{} & & \ci{(\textminus3.31, 2.16)} & \ci{(\textminus19.3, \textminus9.6)} & \ci{(8.5, 18.1)} & \ci{(0.804, 0.959)} & & \\
    \bottomrule
  \end{tabular}
  \par\smallskip
  \begin{minipage}{\linewidth}\footnotesize
  LoA, 95\% limits of agreement. CIs are $t$-based for the bias, exact~\cite{carkeet2015}
  for each limit and Fisher-$z$ for the concordance correlation coefficient (CCC).
  $|d|\le5$, differences of at most 5 units. $p$, Wilcoxon signed-rank test. Subsets
  overlap.
  \end{minipage}
\end{table}

\subsection{Dependence on ECG quality}

Absolute disagreement increased as fewer ECG triggers were retained ($\rho=-0.44$,
$p=0.017$ for LVEF; $\rho=-0.56$, $p=0.002$ for heart rate; \cref{fig:agreement}c,\,d).

\subsection{Motion-corrected images}\label{sec:images}

\begin{figure}[tbp]
  \centering
  \input{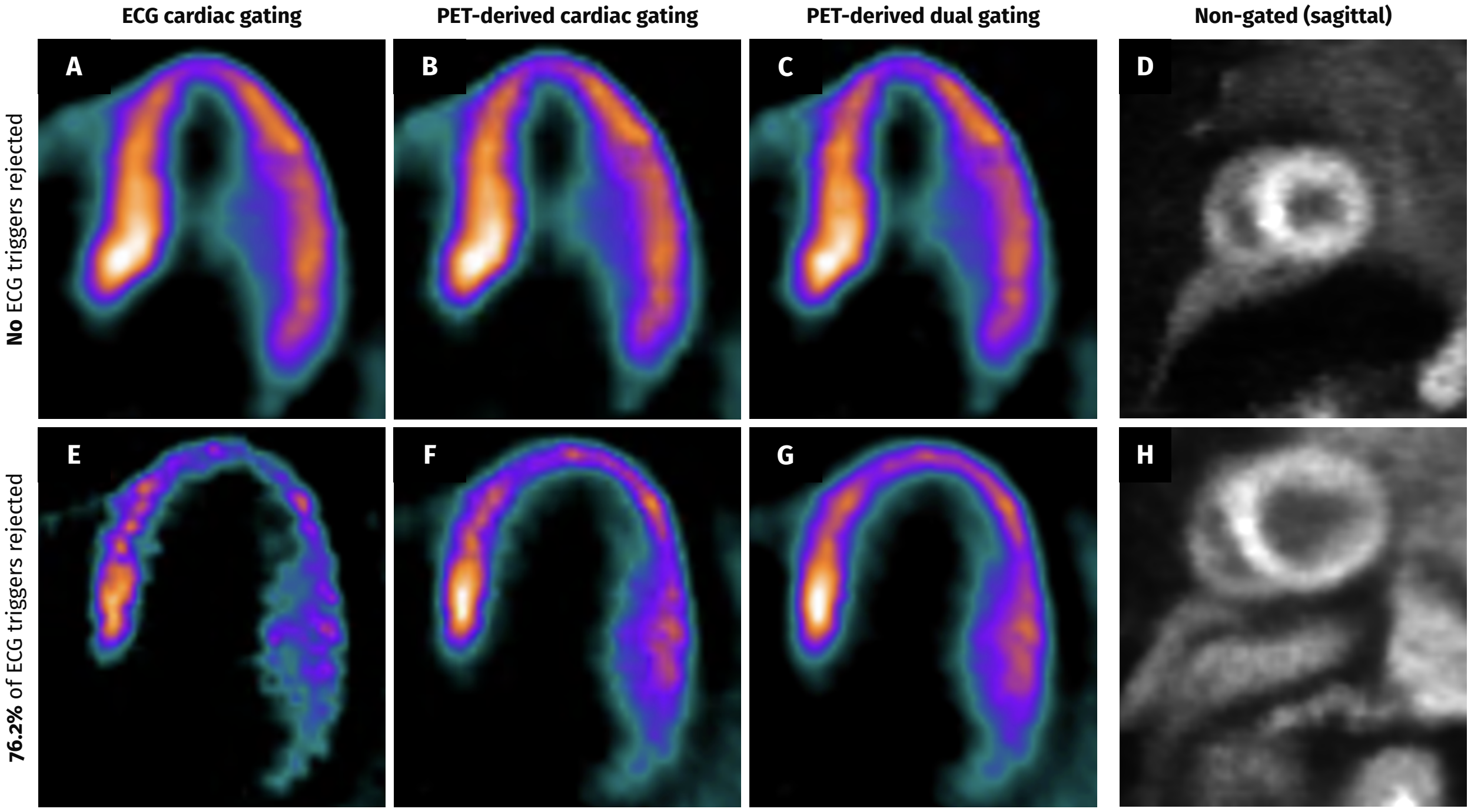}
  \caption{Motion-corrected images of two rest acquisitions. \textbf{(A--D)}~An
  acquisition with no ECG cycle rejected. \textbf{(E--H)}~An acquisition flagged for poor ECG quality, with
  108 of 453 ECG cycles retained; LVEF was 9\% with ECG gating (E) and 33\% with PET
  gating (F). Gated images (A--C, E--G) were registered non-rigidly after reconstruction.
  Non-gated reconstructions (D, H) are sagittal planes of the reconstructed volume in
  linear gray scale, for anatomical context only.}
  \label{fig:cases}
\end{figure}

In a rest acquisition with no ECG cycle rejected, myocardial contours were
similar after ECG, PET-derived cardiac and PET-derived dual gating (\cref{fig:cases}A--C). In
a bad ECG case (rest), with 108 of 453 ECG cycles retained, the ECG-gated myocardium was fragmented and
both PET-gated images were continuous (\cref{fig:cases}E--G); LVEF was 9\% with ECG gating and
33\% with PET gating, and mean heart rate was 51.4 and 78.2~beats/min. The same
participant's stress acquisition (4.7\% rejected) yielded LVEF of 42\% (ECG) and 36\% (PET).
In both examples, adding respiratory correction produced little visible change.

\section{Discussion}

\subsection{Agreement and its limits}

With reliable ECG the two gating methods agreed closely. Every LVEF difference was within
10\%, and the limits of agreement, approximately $\pm9$\%, were similar in
width to those between ECG-gated \NH{} PET and cardiac magnetic resonance (CMR) ($-7.9$\% to $6.8$\%)~\cite{maurer2023},
although those limits describe agreement with a different reference. Nevertheless, the CIs of the limits do not
exclude individual differences above 10\%, and a non-significant Wilcoxon test is
not evidence of equivalence. A heart-rate offset of approximately one quarter beat per minute was
statistically detectable, but clinically negligible.

Much of the overall disagreement arose from acquisitions with compromised ECG, and disagreement increased as triggers were rejected. This pattern is expected if the error lies in the ECG, but it cannot establish which estimate is closer to the truth, because the reference degrades with ECG quality. In one patient with a bad ECG, ECG gating yielded an LVEF of 9\% with a fragmented myocardial wall and PET gating yielded 33\% with a continuous wall. The same patient's stress acquisition,
with reliable ECG (42\% ECG, 36\% PET), is closer to the PET-derived value.

Rejection rate is an incomplete measure of ECG quality. One subject with 85.0\% rejection had LVEF agreement to within 1\%, whereas another patient with 25.4\% rejection differed by 13\%. This is likely due to rejection counting the triggers discarded, not whether those retained sampled the cycle correctly. In two patients the PET-derived rate was 7--10~beats/min below the ECG rate despite modest rejection (8.3\% and 12.8\% of triggers),
which is consistent with irregular rhythm or detection errors, where electrical and
mechanical beat detection can diverge. Our data cannot distinguish missed PET maxima from
extra ECG detections.

\subsection{Comparison with previous work}

Tracer, scanner, signal model and reference differ between studies. B\"uther et al.\
reported an LVEF correlation of 0.95 with ECG gating for
\textsuperscript{18}F-FDG~\cite{buther2009}; here it was 0.92 overall and 0.96 with
reliable ECG, although correlation measures association rather than
agreement~\cite{bland1986}. Guijarro Gil et al.\ reported a mean absolute LVEF error of
1.8\% in 15 \textsuperscript{82}Rb scans~\cite{guijarrogil2026}; here it was 3.4\%
with reliable ECG and 5.2\% overall. Note that their approach removes respiratory
motion first, starts from an anatomy-based estimate, groups voxels by phase and updates
the signal over time to follow tracer kinetics. Our present method uses no anatomical
prior and a single spectral selection over the whole acquisition.

\subsection{Design choices}

The $\tICV$ window, frequency bands and number of
components were set empirically. Because the window is count-dependent, its behavior may
change with injected activity, scanner sensitivity and body habitus, although in this
largely obese cohort it produced triggers in every acquisition. The 1.0-Hz lower cardiac
band edge lies above some resting heart rates; the fundamental was recovered at
57--59~beats/min, but bradycardia and arrhythmia were not studied. A single selection over
the whole acquisition assumes stationarity, and bolus transit and redistribution of
\NH{} can add power within the bands~\cite{schleyer2014}; time-varying
selection~\cite{schleyer2014,guijarrogil2026} would address this, and the errors in the
first minute of \cref{fig:hrtrace} are of the kind that such selection would address. Finally, in the
example of \cref{fig:trace}b the R wave coincided with the signal minimum, so there PET
gate~5 corresponds to ECG gate~1. This should have little effect on LVEF, which uses
the volume extremes across gates, but gate-specific analyses would need the gates
re-referenced, and the sign of the component is not guaranteed to be the same in every
acquisition~\cite{bertolli2017}.

\subsection{Respiratory and dual gating}

Dual gating with motion-frozen registration has improved myocardial contrast and wall
definition~\cite{slomka2015}, and respiratory correction changes ventricular volumes and
LVEF~\cite{tang2017,martinezlucio2026}. In the present study it produced little visible change in the illustrated images. We
recorded no respiratory reference, compared no bin numbers, measured no residual
displacement and measured LVEF only on cardiac-gated series, so the respiratory signal is
unvalidated, and its sensitivity to \NH{} kinetics is a recognized source of error~\cite{schleyer2014}.
The study demonstrates that dual reconstruction is feasible with PET-derived triggers, but not that it provides additional benefit. Measuring LVEF on the respiratory-corrected cardiac gates and validating
the respiratory trace against a belt or optical signal are logical next steps.

\subsection{Limitations}

The study is retrospective and comes from one center, one scanner and one tracer, with 29
acquisitions from 24 patients. Only two acquisitions were flagged for poor ECG and three
had more than 50\% of triggers rejected, so the behavior of the method when the ECG is
unreliable, the setting in which it is most needed, rests on few cases. No independent
measure of ventricular function was available; the comparison therefore establishes
agreement with ECG gating and not accuracy, and where the two methods disagreed we could
not determine which was correct. LVEF was computed with one software package on
eight-gate series. The ECG acceptance window was set for each acquisition, so the
percentage of triggers rejected depends on that setting as well as on the ECG signal. The
pipeline parameters were fixed empirically and were neither optimized nor tested for
sensitivity, and only the first 12~min of each acquisition were analyzed.
The PET-derived respiratory signal was used for dual gating but was not compared with an
external respiratory measurement.
The principal practical limitation is computation. The method reconstructs 14{,}400
frames per acquisition offline with a research toolbox, which is not compatible with
routine clinical use. However, faster list-mode
reconstruction~\cite{spanglerbickell2021} is clinically available and such approaches are
likely clinically feasible now.

\section{Conclusion}

Triggers derived from 50-ms list-mode reconstructions produced a cardiac-gated \NH{} PET
series in all 29 acquisitions. With reliable ECG, LVEF agreed with ECG gating to within
approximately $\pm9$\% and heart rate to within approximately $\pm5$~beats/min.
Disagreement increased as ECG triggers were rejected; in such acquisitions, the PET-derived series offers a second reconstruction whose accuracy requires an independent reference. The same signals
support dual-gated reconstruction, whose added value remains to be measured.

\FloatBarrier
\section*{Declarations}
\small

\subsubsection*{Ethics}
The University of Wisconsin Health Sciences Institutional Review Board approved this
retrospective study and waived informed consent (protocol 2016-0418).

\subsubsection*{Data and code availability}\label{sec:availability}
Per-acquisition measurements are given in \cref{tab:peracq}. A Python implementation of
the trigger-extraction and gating method, with a browser demonstration on synthetic data,
is available at \url{https://github.com/uw-rad-mitrp/cardiac-ddg}. The
reconstruction and registration software are proprietary and cannot be shared. Image and list-mode data cannot be shared because of patient confidentiality and
institutional restrictions.

\subsubsection*{Funding}
Department of Radiology, University of Wisconsin--Madison; GE HealthCare.

\subsubsection*{Competing interests}
K.-H.S.\ and M.S.-B.\ are employees of GE HealthCare. The other authors declare no
competing interests.

\subsubsection*{Author contributions}
C.R.R.\ analyzed and interpreted the patient data. A.B.M.\ conceived the study.
K.-H.S.\ and M.S.-B.\ assisted with offline reconstruction and image registration and
did not process or handle any of the data. C.R.R.\ and A.B.M.\ wrote the manuscript.

\subsubsection*{Acknowledgments}
We thank Joanna E.\ Kusmirek, M.D., for guidance and advice, and the patients,
technologists and staff of WIMR Imaging Services at the University of Wisconsin--Madison.

\normalsize
\bibliographystyle{unsrtnat}
\bibliography{references}

\end{document}